\documentclass[sigconf,nonacm]{acmart}
\usepackage{balance}
\begin{document}

\title{Context Clash: Prevalence and Limits of Lightweight Detectors for
Cross-Tool Coding-Agent Instruction Conflicts}
\renewcommand{\shorttitle}{Context Clash}

\author{Aditi Patodiya}
\authornote{Author's accepted manuscript for the 42nd ACM/SIGAPP Symposium on Applied Computing (SAC 2027).}
\orcid{0009-0002-3162-4863}
\affiliation{\institution{Independent Researcher}\city{Milpitas}\state{California}\country{United States}}
\email{aditi.patodia31@gmail.com}

\begin{abstract}
Repository-level instructions act as persistent configuration for coding
agents, yet projects increasingly maintain parallel files for different tools.
These files can appear reasonable in isolation while prescribing incompatible
actions. We estimate how often such cross-tool conflicts occur and test whether
lightweight screeners can distinguish them from legitimate tool-specific
guidance. Two annotators independently reviewed every eligible file pair in a
probability sample of 128 repositories, followed by evidence-based
adjudication. Conflicts affect roughly one in five eligible repositories and
most often concern commands or toolchains. Under either annotator's
independent labels, the lower confidence bound stays above one in ten.
We evaluate lexical similarity,
natural language inference (NLI), and a structured-atom model on a
repository-disjoint held-out benchmark. At thresholds chosen to target high precision,
each recovers at most one held-out conflict. In an exploratory post hoc
analysis, the 37 pairs that NLI ranks highest contain 13 of the 23 held-out
conflicts, which suggests NLI could help prioritize human review. These
results establish cross-tool inconsistency as a measurable maintenance
problem and provide a benchmark that separates conflicts from legitimate
tool-specific differences.
\end{abstract}



\maketitle

\section{Introduction}

Repository instructions have become part of the interface between a software
project and an AI coding agent. A file may tell an agent which command runs the
tests, where a new component belongs, which API is deprecated, or which files
must never be edited. Unlike a README that an agent may or may not retrieve,
these files are commonly loaded as persistent context. Their wording can
therefore alter both an agent's decisions and the cost of a session.

The interface is fragmented. Claude Code, GitHub Copilot, Gemini CLI, Cursor,
and tool-independent agents recognize different filenames and scoping rules.
Teams that support more than one tool often keep parallel files. This creates a
quiet maintenance problem: a build command is updated in one file, a version is
bumped in another, and an architectural rule survives in a third. All three
files can look sensible when reviewed alone while describing incompatible
versions of the same repository.

Consider a developer running a repository's test script. In one sampled
project, \texttt{CLAUDE.md} forbids \texttt{uv run python test.py} and
suggests \texttt{bash test} or \texttt{uv run test.py} instead.
The same project's Cursor rules give the forbidden
command as an example of how a background agent should run an existing script.
Two developers using different assistants could therefore get opposite advice
on the same task, even if each assistant reads only its own file.
Both annotators independently marked this pair as conflicting. Had the rules
applied to different scripts, the shared command alone would not justify that
judgment.

That distinction matters at population scale. Our design-weighted estimate is
20.83\%: about one in five eligible repositories has at least one cross-tool
conflict.

Studies have characterized the adoption, structure, content, and
maintenance of context files~\cite{chatlatanagulchai2026readmes,
galster2026configuring,mohsenimofidi2026context}, evaluated their
effects on task success and efficiency~\cite{gloaguen2026agents,
lulla2026impact,khatri2026context,zhang2026guardrails}, and examined instruction
adherence~\cite{mcmillan2026adherence}. Treude and Baltes connect stale context
files to documentation consistency~\cite{treude2026rot}. Dos Santos et
al.~\cite{santos2026smells} catalog configuration smells, including conflicts
inside an individual file. Shanto et al.~\cite{shanto2026template} examined
386 matched section pairs across instruction formats. They found 62 instances
of divergent guidance and no explicit contradictions. We compare complete
files, including rules that occur under different headings, and estimate how
often a repository contains at least one operational conflict.

We treat a repository's context files as a distributed configuration. This
framing changes the unit of analysis from one document to a set of partially
overlapping views. It also prevents a tempting but invalid shortcut: textual
difference is not conflict. Tool-specific setup can be complementary, and two
commands can be correct for different packages or environments. We count a
conflict only when statements share a subject and operational scope but cannot
be satisfied together.

We ask two questions:

\begin{description}
  \item[RQ1:] How prevalent are human-confirmed conflicts across repository-level
    instructions for different coding tools, and what forms do they take?
  \item[RQ2:] How accurately can lightweight screeners detect true conflicts
    without flagging intentional specialization?
\end{description}

The study makes three contributions:

\begin{itemize}
  \item a design-weighted estimate of cross-tool conflict prevalence from an
    independently annotated probability sample, together with a conflict
    taxonomy, sensitivity analyses, and exploratory associations;
  \item the human-labeled \emph{Context Clash} benchmark, with adjudicated
    labels for complete instruction-file pairs, repository sampling weights,
    frozen detector scores, and analysis code (Section~\ref{sec:artifact}); and
  \item an end-to-end feasibility benchmark for three reproducible lightweight screeners,
    showing that none reliably detects conflicts at high precision on unseen
    repositories, together with an exploratory ranking analysis for human review.
\end{itemize}

\section{Background and Related Work}

\subsection{Repository context for coding agents}

Context files encode a mixture of repository facts and normative guidance.
Chatlatanagulchai et al.~\cite{chatlatanagulchai2026readmes} characterized the
structure, maintenance, and content of 2,303 context files from 1,925
repositories. Mohsenimofidi et al.~\cite{mohsenimofidi2026context} examined
repository context engineering, while Galster et
al.~\cite{galster2026configuring} compared configuration mechanisms across five
coding tools and found that context files dominate more advanced mechanisms.
Their public dataset underpins our sampling frame~\cite{galster2026dataset}.
Recent work also documents how these files grow and change. Voria
et al.~\cite{voria2026maintain} propose commit-level analysis of instruction-file
maintenance and evolution, while Sun et al.~\cite{sun2026cursorrules} analyze
12,110 \texttt{.cursorrules} files and their maintenance patterns. Chakrabarti
\cite{chakrabarti2026remembering} found that agentic instruction files more
than tripled over their observed lifetimes, and Abubakar et
al.~\cite{abubakar2026plans} identified task-specific agent plans as a distinct
repository-preserved guidance artifact. As instruction files accumulate across
parallel formats, keeping them consistent becomes more important.

Whether context improves an agent is unsettled. Gloaguen et
al.~\cite{gloaguen2026agents} found that context files did not generally improve
task success and increased inference cost, although agents tended to follow the
instructions. Khatri~\cite{khatri2026context} likewise found little correctness
effect in a smaller two-agent ablation, while Lulla et
al.~\cite{lulla2026impact} reported lower median runtime and output-token use in
their setting. Probe-and-refine guidance can improve coverage when guidance is
tuned from observed failures~\cite{shepard2026probe}. Taken together, these
results suggest that the quality and relevance of the instructions matter at
least as much as their presence. Zhang et
al.~\cite{zhang2026guardrails} further found polarity-dependent effects while
studying 25,532 individual rules and controlled single-file substitutions. That
scale strengthens the case that persistent configuration can affect agents,
but it does not test consistency among parallel files maintained for different
tools.

\subsection{Quality, staleness, and contradiction}

Treude and Baltes~\cite{treude2026rot} describe \emph{context rot}: repository
guidance becomes stale as the code evolves. Their preliminary analysis tests
references from configuration files against code. Dos Santos et
al.~\cite{santos2026smells} instead examine six smells in 100 configuration
files. One smell concerns contradictory statements within a file; their
heuristic detector illustrates the difficulty of obtaining high precision.
Yan~\cite{yan2026deny} separately shows that natural-language security rules in
\texttt{CLAUDE.md} often lack a matching built-in enforcement control, further
distinguishing written guidance from enforceable configuration.
McMillan's factorial study~\cite{mcmillan2026adherence} manipulates adjacent-file
contradiction among other structural factors, but uses synthetic instructions
to measure adherence and does not mine parallel tool views maintained in
repositories.

The broader software-engineering literature treats inconsistency as a relation
among overlapping views, not as textual difference. Nuseibeh et
al.~\cite{nuseibeh2001inconsistency} argue that inconsistencies should be made
visible and managed rather than automatically erased. Goal-oriented
requirements work likewise distinguishes divergence from genuine conflict and
tests whether competing requirements can be satisfied together
\cite{vanlamsweerde1998conflicts}. Consistency checking for design models can be
highly effective when engineers provide formal rules~\cite{egyed2011inconsistencies};
repository instructions instead mix prose, commands, paths, versions, and
implicit scope without a shared schema.

Generic textual-contradiction research reaches a related conclusion:
contradiction is rare, heterogeneous, and often requires determining whether
two statements concern the same event or situation
\cite{demarneffe2008contradictions}. That requirement maps here to operational
scope and repository state. It motivates our natural language inference (NLI) baseline and explains
why sentence-level contradiction scores need not transfer to independently
maintained coding-tool views.

Requirements-conflict detectors offer an adjacent technical baseline. ALICE
combines formal logic with LLM judgments for controlled natural-language
requirements~\cite{gartner2024alice}, while Wang et al.~\cite{wang2026transfer}
train dual encoders across requirement domains. Neither study evaluates
parallel repository instruction files.

Mason's \emph{Arbiter} combines formal rules with multi-model LLM review to
detect interference in vendor system prompts~\cite{mason2026arbiter}. It is the
closest detection-method precursor, but its unit is the vendor prompt rather
than naturally coexisting repository files, and it does not estimate
repository-level prevalence.

Table~\ref{tab:positioning} compares our study with the closest empirical work.
Its distinguishing elements are a probability-based sample of co-maintained
cross-tool views and detector evaluation against complete-file human judgments.

\begin{table*}[t]
  \caption{Relationship to the closest empirical work. ``Natural'' means that
  the compared guidance coexisted in repositories rather than being injected
  for an experiment.}
  \label{tab:positioning}
  \centering
  \footnotesize
  \begin{tabular}{lllll}
    \toprule
    Study & Primary unit & Natural & Cross-tool & Human conflict gold \\
    \midrule
    Agent READMEs~\cite{chatlatanagulchai2026readmes} & Individual context files & Yes & No & No \\
    Configuring tools~\cite{galster2026configuring} & Tool mechanisms & Yes & Descriptive & No \\
    Guardrails~\cite{zhang2026guardrails} & Individual persistent rules & Experimental & No & No \\
    Adherence~\cite{mcmillan2026adherence} & Injected file structures & Experimental & Adjacent views & No \\
    Context rot~\cite{treude2026rot} & File-to-code references & Yes & No & No \\
    Configuration smells~\cite{santos2026smells} & Individual \texttt{AGENTS.md} files & Yes & No & Limited \\
    Instruction templates~\cite{shanto2026template} & Matched section pairs & Yes & Yes & Section pairs \\
    Context Clash & Complete cross-tool file pairs & Yes & Yes & Yes \\
    \bottomrule
  \end{tabular}
\end{table*}

\section{Study Design}

To answer RQ1, we combine probability sampling with independent full-document
annotation and design-based prevalence estimation. To answer RQ2, we compare
three lightweight screeners on a repository-disjoint held-out benchmark. The
annotators used a fixed protocol for confirmatory labeling. After full-document
adjudication and atom extraction, we narrowed the study to these two questions
and specified the detector comparison before generating its predictions.
We dropped the planned human labeling of atom pairs and the longitudinal
and behavioral analyses before any of those efforts produced results.
Pilot repositories used to refine the codebook are excluded from the
prevalence sample. Section~\ref{sec:artifact} describes the replication materials.

\begin{figure*}[t]
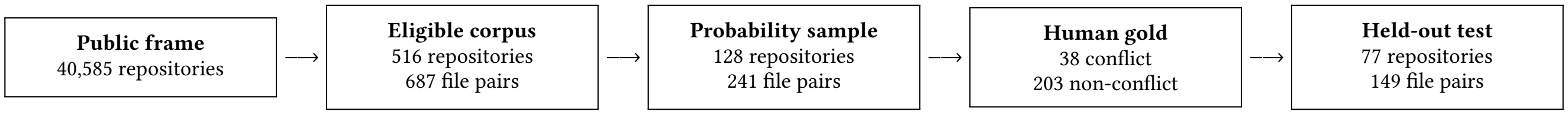

  \centering
  \footnotesize
  \setlength{\fboxsep}{5pt}
  \begin{tabular}{@{}c@{\;${\longrightarrow}$\;}c@{\;${\longrightarrow}$\;}c@{\;${\longrightarrow}$\;}c@{\;${\longrightarrow}$\;}c@{}}
    \fbox{\parbox{0.15\textwidth}{\centering\textbf{Public frame}\\
      40,585 repositories}} &
    \fbox{\parbox{0.15\textwidth}{\centering\textbf{Eligible corpus}\\
      516 repositories\\687 file pairs}} &
    \fbox{\parbox{0.15\textwidth}{\centering\textbf{Probability sample}\\
      128 repositories\\241 file pairs}} &
    \fbox{\parbox{0.15\textwidth}{\centering\textbf{Human gold}\\
      38 conflict\\203 non-conflict}} &
    \fbox{\parbox{0.15\textwidth}{\centering\textbf{Held-out test}\\
      77 repositories\\149 file pairs}} \\
  \end{tabular}
  \caption{Study flow. Every eligible pair inside a sampled repository is
  retained; repositories, rather than file pairs, define the sampling,
  bootstrap, and detector-split clusters.}
  \label{fig:study-flow}
  \Description{A left-to-right study flow: 40,585 public repositories are
  filtered to 516 with at least two tool-specific instruction files; 128
  repositories contribute 241 independently reviewed file pairs; human
  adjudication yields 38 conflicts and 203 non-conflicts; repository-disjoint
  development and test splits evaluate three lightweight detectors.}
\end{figure*}

Figure~\ref{fig:study-flow} traces the frozen frame, sample, human gold
standard, and repository-disjoint detector evaluation.

\subsection{AI-assisted research process}

Generative AI assisted with design critique, literature searches, research code
and test scaffolding, and grammar and clarity suggestions. The human
author made the study decisions, checked the cited sources, reviewed and ran
the code, and verified the transformations, analyses, results, and claims.
Generative-AI output was never used as a ground-truth label. The experimental
API calls to the OpenAI atom extractor are part of the study apparatus; their
configuration and usage are recorded in the study provenance.

\subsection{Definitions}

An \emph{instruction atom} is the smallest independently meaningful normative
statement or concrete repository fact. Each record links the atom to an exact
source span and captures its modality, subject, action or fact, and guidance
category. Separate fields hold named entities, commands, versions, and any
explicit path, task, language, or environment scope.

For interpretation, two atoms can be equivalent, compatible, scope-distinct,
conflicting, unrelated, or unclear. These candidate relations support retrieval
and scoring; human judgment is made on both complete files. Conflict
requires three conditions: the statements concern the same subject, their
operational scopes overlap, and a competent agent cannot satisfy both.
Confirmed file-pair conflicts are further typed as
polarity, command or toolchain, version or dependency, architecture or
location, style or API, validation or release, safety or permission, or other.

\subsection{Source population and file selection}

We use the frozen Zenodo record 20090356 for \emph{A Dataset of Agentic AI
Coding Tool Configurations}~\cite{galster2026dataset}. It contains a 40,585-repository
sampling frame and configuration artifacts from 4,738 repositories. The
versioned archive preserves each project's files together, allowing both
annotators to review the same bytes. It covers active public GitHub projects
in ten languages. Our estimate applies to the eligible repositories within
that frame. We retain
engineered projects with readable, non-empty, English, non-reference files for
at least two tools. The primary paths are root-level \texttt{AGENTS.md},
\texttt{CLAUDE.md} (including \path{.claude/CLAUDE.md}), \texttt{GEMINI.md}
(including \path{.gemini/GEMINI.md}),
\path{.github/copilot-instructions.md}, and \texttt{.cursorrules}. If both a
root and hidden-directory form exist for one tool, the root form is canonical.

This procedure yields 516 repositories, 1,112 canonical files, and 687
unordered cross-tool file pairs. Fifty pairs are exact byte-for-byte copies.
The retained views are concentrated in \texttt{AGENTS.md}, Claude, and Copilot,
while Cursor and Gemini are much rarer (Table~\ref{tab:corpus}). Three
repositories used for feasibility inspection were removed before sampling,
leaving 513 repositories and 684 pairs in the confirmatory frame.

\begin{table}[t]
  \caption{Canonical files in the cross-sectional corpus. A repository can
  contribute more than two files.}
  \label{tab:corpus}
  \centering
  \begin{tabular}{lr}
    \toprule
    Tool view & Files \\
    \midrule
    AGENTS.md & 374 \\
    Claude & 363 \\
    Copilot & 306 \\
    Cursor & 42 \\
    Gemini & 27 \\
    \midrule
    Total & 1,112 \\
    \bottomrule
  \end{tabular}
\end{table}

\subsection{Cross-sectional sampling and annotation}

We grouped repositories by their exact set of tools and sampled 128. We
included every repository in the small strata and used proportional sampling
with a minimum allocation in the others. Within each sampled repository we
reviewed every eligible pair: 241 pairs across 307 files. Identical files
shared an extraction result, leaving 285 distinct file contents. Each
repository contributes one prevalence outcome, weighted by the inverse of its
inclusion probability.

The author and an external software engineer first labeled 30 calibration
pairs from distinct repositories outside the pilot and confirmatory sets.
After resolving codebook questions, each independently read both files in
every confirmatory pair, recording conflicting passages and their shared
scope. Both were blind to detector outputs and to one another's labels.
Review packets kept a repository's files together and randomized repository
order. We report raw agreement and Cohen's $\kappa$ before adjudication.
The author then resolved disagreements and checked the complete positive
inventory against the source files.

We estimate resolved-case prevalence with a fixed-size, within-stratum
repository percentile bootstrap. Noncensus strata are sampled with replacement
at their observed sizes, census strata are held fixed, and no separate
finite-population correction is applied to partially sampled strata. We also
report bounds that assign every unclear repository to either outcome. H1 is
supported only if its one-sided 95\% lower bootstrap bound exceeds 10\% when all
unclear repositories are treated as non-conflicting. The 10\% threshold was
fixed as the level at which conflicts would constitute a material maintenance
problem rather than isolated anomalies.
As a post hoc sensitivity analysis, we rerun the same design-weighted estimator
and bootstrap on each annotator's complete independent label set.
For detector sensitivity, we likewise rescore the frozen held-out predictions
under each label set while holding the split, rankings, and top-quarter cutoff
(37 pairs) fixed.

\subsection{Automated conflict detection}

The extractor produced 20,675 source-validated instruction atoms. In the
test-script example, two atoms refer to the same command, one prohibiting it
and the other prescribing its invocation. A shared command can therefore help
retrieve a pair even when the rules have opposite meanings.
Evidence validation rejected 52 of 2,193 extraction units (2.37\%). The affected
file pairs remain in the end-to-end evaluation. Candidate atom pairs are
retrieved outcome-blind using shared entity or command cues, version and
modality differences, and within-category similarity, then capped at 20 per
file pair. We locked the full-document labels before generating predictions.

We separated development and test repositories, stratifying on whether each
contained a conflict. Each held-out file pair contributes equally to the
RQ2 detector metrics. RQ1 uses sampling weights to estimate repository-level
prevalence across the eligible frame.
The lexical baseline takes the
maximum lexical or normalized-subject similarity among shortlisted candidates.
A frozen DeBERTa-v3 NLI baseline~\cite{he2021deberta,reimers2021nli} evaluates
each candidate in both directions and takes the larger contradiction
probability. The structured-atom model fits an L2-regularized logistic model on eight
prespecified file-pair aggregates from the structured atoms: candidate count,
lexical and subject similarity, entity and command overlap, version mismatch,
opposing modality, and category agreement. We fit the model and select thresholds on development
repositories alone.

We targeted 0.80 development precision because each false alert costs a
maintainer a review. Only pairs with a nonempty shortlist can trigger an
alert. If no threshold meets the target, we set the cutoff just above the
highest development score among pairs with candidates. A test pair must then
exceed that development maximum to trigger an alert. Lexical and NLI assign
zero to empty shortlists. We score
precision, recall, and F1 on every resolved test pair, including retrieval
misses, with repository-clustered percentile-bootstrap intervals. H2 requires positive
paired-bootstrap 95\% lower bounds for held-out file-pair F1 gains over both
lexical and NLI. All three screeners can score the extracted features locally.
The LLM used for extraction saw one document at a time. A judge would instead
receive both files and predict their compatibility. That comparison remains open.

\section{Results}

\subsection{Prevalence and forms (RQ1)}

Cross-tool conflicts affect roughly one in five eligible repositories. The
design-weighted estimate is 20.83\%, with a repository-clustered bootstrap 95\%
CI of 12.87--29.44\%. Because no repository remains unclear, the resolved
estimate and unclear-case bounds coincide. The conservative one-sided 95\%
lower bound is 14.01\%, above H1's 10\% practical threshold, so H1 is supported.
Prespecified filters yield estimates from 18.48\% to 24.50\%. They limit the
data to root forms or multi-commit files, or exclude exact copies or AI-created
files. Together, the main estimate and sensitivity checks support the conclusion
that cross-tool inconsistency is a material maintenance problem.

The independent pair decisions agree on 216 of 241 cases (89.63\%), with
Cohen's $\kappa=0.629$. Of the 25 discordant labels, adjudication resolved 12 as
conflicts and 13 as non-conflicts; review of the complete positive inventory
also overturned two concordant positives.
Final labels contain 38 conflicting pairs, 203 non-conflicting pairs, and no
unclear pair. Those conflicts occur in 28 of the 128 sampled repositories and
contain 54 separately recorded incompatibilities.
With the author annotator's complete labels, weighted prevalence is 17.30\%
(one-sided 95\% lower bound: 11.59\%). With the external annotator's labels, it
is 21.88\% (one-sided 95\% lower bound: 14.78\%). H1 holds under either
independent label set.

Across the five common file combinations, estimates range from 9.66\% to
21.77\% (Table~\ref{tab:tool-pairs}). Most intervals are wide, so the
estimates give little basis for ranking tool combinations. Some file pairs
can reach the same assistant. For example, Copilot Chat in VS Code supports both root \texttt{AGENTS.md}
and the repository-wide Copilot instructions~\cite{githubCustomInstructions}.
Among repositories with that pair, 20.22\% had conflicting guidance
(95\% CI 7.50--34.87\%). The snapshot records the files present. It cannot
establish which files a developer's session loaded.

\begin{table}[t]
  \caption{Design-weighted prevalence for tool pairs represented by at least
  20 population pairs. Counts give sampled/population file pairs.
  Brackets give repository-clustered intervals where estimable.}
  \label{tab:tool-pairs}
  \centering
  \footnotesize
  \begin{tabular}{lrr}
    \toprule
    Tool pair & Sample/population & Prevalence [95\% CI] \\
    \midrule
    AGENTS--Claude & 49/232 & 21.77 [8.84, 36.77]\% \\
    AGENTS--Copilot & 40/178 & 20.22 [7.50, 34.87]\% \\
    Claude--Copilot & 42/165 & 18.43 [7.14, 32.10]\% \\
    Claude--Cursor & 23/24 & 12.50\% \\
    AGENTS--Cursor & 21/22 & 9.66 [4.55, 19.89]\% \\
    \bottomrule
  \end{tabular}
\end{table}

For Claude--Cursor, all three observed conflicts occur in fully sampled
strata. The sampled portion of the remaining stratum has none, so the
bootstrap gives no variation from which to estimate an interval. Depending
on the single unsampled pair, the frame contains three or four conflicts
among 24 pairs (12.50--16.67\%).

Table~\ref{tab:conflict-types} summarizes the 58 type mentions recorded across
the 38 conflicting file pairs.

\begin{table}[t]
  \caption{Conflict-type mentions among 38 conflicting file pairs. A pair can
  contain multiple types and multiple separately recorded conflicts.}
  \label{tab:conflict-types}
  \centering
  \begin{tabular}{lr@{\hspace{1.2em}}lr}
    \toprule
    Type & $n$ & Type & $n$ \\
    \midrule
    Command/toolchain & 16 & Style/API & 11 \\
    Polarity & 8 & Architecture/location & 7 \\
    Version/dependency & 6 & Validation/release & 5 \\
    Other & 4 & Safety/permission & 1 \\
    \bottomrule
  \end{tabular}
\end{table}

Command and toolchain conflicts are most frequent (16 mentions), followed by
style and API conflicts (11); the safety and permission category appears once.

Table~\ref{tab:examples} illustrates why textual difference is an inadequate
proxy. Each row pairs two independently maintained rules whose operational
scopes overlap but that cannot both guide the same action. The examples are
traceable to the frozen source archive through the artifact.

\begin{table*}[t]
  \caption{Representative adjudicated conflicts. Prose is shortened with
  ellipses; command names and API terms are preserved. The first row shows
  the test-script example from the introduction.}
  \label{tab:examples}
  \centering
  \footnotesize
  \begin{tabular}{p{0.13\textwidth}p{0.36\textwidth}p{0.36\textwidth}}
    \toprule
    Type & Tool view A & Tool view B \\
    \midrule
    Polarity & ``NEVER use: \texttt{uv run python test.py}'' &
      The same command is marked correct with ``NO EXCEPTIONS'' \\
    Validation & ``Docs-only ... none by default'' & ``Run tests after
      changes: Always run the project's test suite'' \\
    Toolchain & ``Run with \texttt{yarn test-e2e}'' &
      ``\texttt{make test-e2e}'' for the same browser suite \\
    Toolchain & Backend testing uses xUnit & ``Write backend tests using TUnit
      with \texttt{[Test]} attributes'' \\
    \bottomrule
  \end{tabular}
\end{table*}

Five prespecified exploratory associations identify where review may be most
valuable (Table~\ref{tab:associations}); three are positive. Longer instruction
files, more tool configurations, and greater asymmetry in file commit counts
are each associated with conflict. Project age and repository size are not.
The tool-count association is partly mechanical because adding tool views also
adds file pairs at risk. These are separate design-weighted models, not causal
effects or a multivariable risk model.

\begin{table}[t]
  \caption{Exploratory repository-level associations. Odds ratios are per one
  standard deviation; intervals use robust standard errors. File length and
  repository size are log-transformed before standardization.}
  \label{tab:associations}
  \centering
  \footnotesize
  \begin{tabular}{lrr}
    \toprule
    Repository characteristic & OR & Robust 95\% CI \\
    \midrule
    Mean instruction-file length & 2.38 & [1.80, 3.17] \\
    Number of configured tools & 1.87 & [1.35, 2.60] \\
    Cross-file commit asymmetry & 1.35 & [1.13, 1.60] \\
    Repository size & 0.99 & [0.80, 1.21] \\
    Project age & 1.00 & [0.81, 1.23] \\
    \bottomrule
  \end{tabular}
\end{table}

\subsection{Detector performance (RQ2)}

Each screener finds at most one of the 23 held-out conflicts at its frozen
operating point (Table~\ref{tab:detector}). In a post hoc analysis, NLI
scores tended to rank conflicting pairs above compatible ones.

\noindent\textbf{Frozen operating points.}
The development set has 15 conflicts in 92 pairs from 51 repositories.
The test set has 23 in 149 pairs from 77 other repositories. Retrieval
selects 4,082 candidates overall. Eleven test pairs have empty shortlists,
all of them non-conflicting. None of the three screeners met the 0.80 precision
target on development data, so all three used the fallback cutoff.
The lexical screener issues no alerts on the
test set. NLI flags seven pairs and the structured-atom model flags three.
Each identifies one conflict among those alerts.

\begin{table}[t]
  \caption{Held-out file-pair detection. Threshold metrics use the frozen
  development-selected operating points; AUROC and average precision (AP) are
  threshold-free. Brackets in the AUROC column give repository-clustered 95\% intervals;
  parentheses give TP/FP/FN counts.}
  \label{tab:detector}
  \centering
  \footnotesize
  \begin{tabular}{lrrr}
    \toprule
    Method & P/R/F1 & AUROC [95\% CI] & AP \\
    \midrule
    Lexical (0/0/23) & 0/0/0 & 0.526 [0.410, 0.629] & 0.156 \\
    NLI (1/6/22) & 0.143/0.043/0.067 & 0.736 [0.601, 0.835] & 0.275 \\
    Structured-atom (1/2/22) & 0.333/0.043/0.077 & 0.606 [0.479, 0.724] & 0.204 \\
    \bottomrule
  \end{tabular}
\end{table}

The repository-clustered 95\% F1 intervals are $[0,0]$, $[0,0.188]$, and
$[0,0.250]$, respectively; none excludes zero, and neither do the corresponding
precision or recall intervals.

\begin{figure}[t]
  \centering
  \includegraphics[width=\columnwidth]{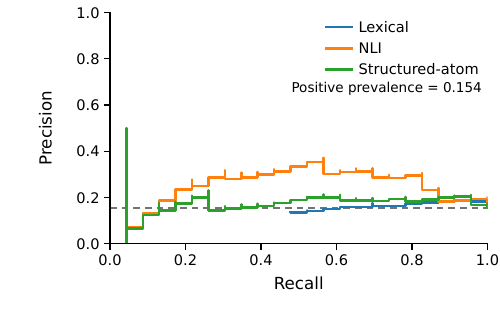}
  \caption{Held-out precision--recall curves for the three frozen lightweight
  detector scores. The dashed line is test-set conflict prevalence (0.154).
  The terminal $(0,1)$ plotting anchor, which has no associated threshold, is
  omitted.}
  \label{fig:pr-curves}
  \Description{Precision--recall curves for lexical, NLI, and structured-atom
  model scores. NLI is generally above the other curves but remains low-precision;
  the lexical curve stays close to the prevalence baseline.}
\end{figure}

\noindent\textbf{Threshold-free diagnostics.}
A post hoc analysis of the frozen test scores quantifies this
contrast (Figure~\ref{fig:pr-curves}). With a positive prevalence
of 0.154, lexical AP is 0.156, essentially the no-skill baseline. NLI has useful
ranking signal: its AUROC is 0.736 (95\% CI: 0.601--0.835) and its AP of 0.275
is about 1.8 times the positive prevalence. Reviewing the top-ranked quarter
of NLI scores (37 pairs) would recover 13 of 23 conflicts (56.5\% recall at
35.1\% precision; repository-clustered 95\% recall CI: 35.0--74.1\%), which
supports triage but not automatic warnings.

\noindent\textbf{Robustness.}
Each annotator independently labeled 25 test pairs as conflicts. With
the rankings fixed, the top 37 NLI pairs contain 13 of the author's positives
and 14 of the external annotator's. With the author's labels, the observed
AUROCs were 0.666 for NLI, 0.625 for the structured-atom model, and 0.520
for lexical similarity. The external annotator's labels gave the same
ordering (0.731, 0.573, and 0.514). Under adjudication
the structured-atom model ranks between lexical and NLI (AUROC 0.606,
AP 0.204).

The structured-atom model's paired F1 gain is 0.077 over lexical (95\% interval:
$[0, 0.250]$) and 0.010 over NLI (95\% interval: $[-0.162, 0.222]$). Because neither lower bound is
positive, H2 is not supported. With only 23 positive test pairs, the interval
against lexical excludes only gains larger than about 0.25 F1; this null
decision is not evidence that the methods are equivalent. Calibration is poor
for all three methods, so their scores should not be read as probabilities.
The structured-atom model's coefficient signs are likewise descriptive rather than
stable explanatory effects; complete calibration and coefficient diagnostics
are included in the artifact.

\noindent\textbf{Error analysis.}
All three screeners miss the test-script conflict in
Table~\ref{tab:examples} at their frozen thresholds. Retrieval places the
two rules about the test command second among 20 candidate atom pairs.
NLI ranks the complete file pair 29th among 149 test pairs. A maintainer
reviewing the top quarter would therefore see this pair despite receiving
no alert. Across the structured-atom model's 22 misses, the most frequent
type mentions are style/API (8), command/toolchain (6), and polarity (6).
The misses span every type present among held-out positives.

Twenty-one of those 22 missed pairs have full shortlists. File-level
labels establish that the two documents conflict, but do not label
individual candidates. A full shortlist can still omit the decisive
passages. Without labels for all candidates, we cannot estimate how often
retrieval misses decisive passages or predict whether a larger shortlist
would help.

The examples in Table~\ref{tab:examples} show what a detector must establish:
whether two commands run the same suite, as in the browser-test case, or whether
an exception covers the change at hand, as in the documentation-only case.

\section{Discussion}

Project policies exposed through different coding tools form a shared
configuration surface. Parallel files can differ harmlessly, but they become
an engineering problem when those differences prescribe incompatible actions.

The 20.83\% weighted prevalence and its conservative lower bound make the
consistency problem more than a collection of isolated anecdotes. Command and
toolchain conflicts are most common, but the inventory spans API conventions,
polarity, architecture, versions, validation, and permissions. Context files
therefore merit the same controls used for replicated configuration. The
exploratory associations sharpen that recommendation: review effort can be
prioritized when files grow long, repositories add tool views, or their update
histories become asymmetric. These signals identify review candidates; they do
not establish why a conflict arose.

These findings extend work on context rot and single-file configuration
smells~\cite{treude2026rot,santos2026smells} by showing that inconsistency also
arises between co-maintained tool views. Reviewing apparent mismatches
preserves legitimate differences in tool-specific guidance~\cite{nuseibeh2001inconsistency}.

\noindent\textbf{Implications for maintenance.}
A conservative workflow suggested by these findings is to keep shared policy
in one canonical source, generate thin tool-specific adapters where formats
permit, assign ownership for the remaining copies, and review all affected
views in the same pull request. A CI check can flag changed commands, versions,
paths, and modal language for review without declaring them conflicts. Tool
vendors can reduce replication by supporting explicit imports, precedence, and
provenance. The benchmark's 203 non-conflicting pairs provide controls for
testing how often such a check would flag compatible files.

\noindent\textbf{Implications for detector research.}
A detector must retrieve the relevant passages and determine whether their
rules can be followed together. Labeling the decisive passages would let us
measure retrieval and classification errors separately. A full-document LLM
judge could also be evaluated against the same human labels while bypassing
candidate retrieval. The replication package includes a script that scores new
detectors' held-out predictions with the metrics in Table~\ref{tab:detector}.
RQ2 is a feasibility benchmark. Fitting the eight-feature
model and choosing its threshold relied on just 15 development positives.
With 23 held-out positives, the F1 differences remain imprecise. These results give maintainers
little basis for letting a screener block commits or rewrite files automatically.
The post hoc NLI ranking
suggests a review workflow worth testing on an independent sample, where
both missed conflicts and the time reviewers spend can be measured.

\section{Threats to Validity}
\label{sec:threats}

\textbf{Construct validity.} We measure incompatible written rules. A
team can receive conflicting guidance across assistants even when each
assistant reads a single file. Measuring effects on an individual session
would require the client version, settings, task, and loaded context.
Maintainer intent also remains unobserved. Scope checks and full-document
adjudication reduce the risk of treating legitimate specialization as a
conflict. Atomization can remove context, so the artifact retains source
spans and missing-atom flags for inspection.

\textbf{Internal validity.} LLM-based extraction can be
nondeterministic. We log requested and returned model identifiers, prompts,
schemas, token usage, run
dates, failures, and raw outputs; structured responses are checked against
source lines. Human annotators remain blind to detector results until labels
are locked. The detector split is repository-disjoint, but the small positive
class limits model complexity and precision. The author adjudicated
disagreements, which may introduce residual bias; H1 nevertheless holds under
either annotator's complete independent labels.

\textbf{External validity.} Sampling weights account for selection from
the 513 eligible repositories. They cannot correct the upstream dataset's
restriction to public, active GitHub projects in ten languages, or our
requirement for readable English instructions for multiple tools. The
one-in-five estimate therefore applies to that frame. Private projects,
teams that configure agents outside the repository, and monorepos relying
on subtree policies may have different rates. We selected one canonical
file per tool and assessed root-form-only sensitivity. A single snapshot
cannot establish when or why the files diverged.

\textbf{Conclusion validity.} Conflicts are likely clustered by repository and
rare in some tool pairs. We therefore retain sampling weights for RQ1, split
detector data by repository, bootstrap at repository level, and report
uncertainty rather than only point estimates. Confirmatory hypotheses and decision rules are reported
with null or contrary results retained. Residual label noise places an upper
bound on measurable detector performance, especially with only 23 held-out
positive pairs.

\section{Ethics, Data, and Reproducibility}
\label{sec:artifact}

The study analyzes public repository files. Humans made every annotation and
adjudication decision. AI tools helped format those decisions for storage.
The replication package uses pseudonymous annotator IDs. It includes the
codebook, adjudicated pair labels, sampling and split manifests, held-out
scores, sensitivity analyses, and code for reproducing the estimates and
curves.
The replication package is archived on \href{https://doi.org/10.5281/zenodo.24599998}{Zenodo}~\cite{patodiya2026contextclashdata}.
The examples can be checked against the versioned source archive.
Its compilation is licensed under CC BY 4.0, and the embedded files retain
their repository licenses. Raw model logs and annotator identity records
remain private.

\section{Conclusion}

The Context Clash benchmark measures a new form of distributed project
configuration: parallel coding-agent instructions. Human review finds conflicts
in an estimated 20.83\% of eligible repositories, with a conservative lower
bound above 10\%. On the held-out benchmark, none of the three lightweight
screeners reliably detects conflicts at high precision. In a post hoc analysis,
the top 37 NLI-ranked pairs contain 13 of 23 held-out conflicts. The benchmark
makes it possible to test whether prioritizing such pairs reduces the time
maintainers spend finding and resolving incompatible guidance.

\bibliographystyle{ACM-Reference-Format}
\balance
\bibliography{references}


\begin{thebibliography}{29}


\ifx \showCODEN    \undefined \def \showCODEN     #1{\unskip}     \fi
\ifx \showISBNx    \undefined \def \showISBNx     #1{\unskip}     \fi
\ifx \showISBNxiii \undefined \def \showISBNxiii  #1{\unskip}     \fi
\ifx \showISSN     \undefined \def \showISSN      #1{\unskip}     \fi
\ifx \showLCCN     \undefined \def \showLCCN      #1{\unskip}     \fi
\ifx \shownote     \undefined \def \shownote      #1{#1}          \fi
\ifx \showarticletitle \undefined \def \showarticletitle #1{#1}   \fi
\ifx \showURL      \undefined \def \showURL       {\relax}        \fi
\providecommand\bibfield[2]{#2}
\providecommand\bibinfo[2]{#2}
\providecommand\natexlab[1]{#1}
\providecommand\showeprint[2][]{arXiv:#2}

\bibitem[Abubakar et~al\mbox{.}(2026)]%
        {abubakar2026plans}
\bibfield{author}{\bibinfo{person}{Muhammad~Auwal Abubakar},
  \bibinfo{person}{Seyedmoein Mohsenimofidi}, \bibinfo{person}{Jai~Lal Lulla},
  \bibinfo{person}{Jie~M. Zhang}, \bibinfo{person}{Christoph Treude},
  \bibinfo{person}{Sebastian Baltes}, {and} \bibinfo{person}{Matthias
  Galster}.} \bibinfo{year}{2026}\natexlab{}.
\newblock \bibinfo{title}{An Exploratory Study of Agent Plans for Agentic {AI}
  Coding Tools in Open-Source Software}.
\newblock
\shownote{Accepted at ESEM 2026, Emerging Results, Vision, and Reflection
  Papers Track}.
\newblock
\showeprint[arxiv]{2608.04661}~[cs.SE]
\href{https://doi.org/10.48550/arXiv.2608.04661}{doi:\nolinkurl{10.48550/arXiv.2608.04661}}


\bibitem[Chakrabarti(2026)]%
        {chakrabarti2026remembering}
\bibfield{author}{\bibinfo{person}{Kushal Chakrabarti}.}
  \bibinfo{year}{2026}\natexlab{}.
\newblock \bibinfo{title}{Why Does {CLAUDE.md} Keep Growing? Catastrophic
  Remembering in Agentic Coding}.
\newblock
\showeprint[arxiv]{2608.11095}~[cs.AI]
\href{https://doi.org/10.48550/arXiv.2608.11095}{doi:\nolinkurl{10.48550/arXiv.2608.11095}}


\bibitem[Chatlatanagulchai et~al\mbox{.}(2026)]%
        {chatlatanagulchai2026readmes}
\bibfield{author}{\bibinfo{person}{Worawalan Chatlatanagulchai},
  \bibinfo{person}{Hao Li}, \bibinfo{person}{Yutaro Kashiwa},
  \bibinfo{person}{Brittany Reid}, \bibinfo{person}{Kundjanasith Thonglek},
  \bibinfo{person}{Pattara Leelaprute}, \bibinfo{person}{Arnon Rungsawang},
  \bibinfo{person}{Bundit Manaskasemsak}, \bibinfo{person}{Bram Adams},
  \bibinfo{person}{Ahmed~E. Hassan}, {and} \bibinfo{person}{Hajimu Iida}.}
  \bibinfo{year}{2026}\natexlab{}.
\newblock \bibinfo{title}{Agent {READMEs}: An Empirical Study of Context Files
  for Agentic Coding}.
\newblock
\shownote{Version 2, August 2026}.
\newblock
\showeprint[arxiv]{2511.12884}~[cs.SE]
\href{https://doi.org/10.48550/arXiv.2511.12884}{doi:\nolinkurl{10.48550/arXiv.2511.12884}}


\bibitem[de~Marneffe et~al\mbox{.}(2008)]%
        {demarneffe2008contradictions}
\bibfield{author}{\bibinfo{person}{Marie-Catherine de Marneffe},
  \bibinfo{person}{Anna~N. Rafferty}, {and} \bibinfo{person}{Christopher~D.
  Manning}.} \bibinfo{year}{2008}\natexlab{}.
\newblock \showarticletitle{Finding Contradictions in Text}. In
  \bibinfo{booktitle}{\emph{Proceedings of ACL-08: HLT}}.
  \bibinfo{publisher}{Association for Computational Linguistics},
  \bibinfo{address}{Columbus, Ohio}, \bibinfo{pages}{1039--1047}.
\newblock
\urldef\tempurl%
\url{https://aclanthology.org/P08-1118/}
\showURL{%
\tempurl}


\bibitem[dos Santos et~al\mbox{.}(2026)]%
        {santos2026smells}
\bibfield{author}{\bibinfo{person}{Helio Victor~F. dos Santos},
  \bibinfo{person}{Vitor Costa}, \bibinfo{person}{Joao~Eduardo Montandon},
  \bibinfo{person}{Luciana~Lourdes Silva}, {and} \bibinfo{person}{Marco~Tulio
  Valente}.} \bibinfo{year}{2026}\natexlab{}.
\newblock \bibinfo{title}{Configuration Smells in {AGENTS.md} Files: Common
  Mistakes in Configuring Coding Agents}.
\newblock
\shownote{26th IEEE International Conference on Source Code Analysis and
  Manipulation}.
\newblock
\showeprint[arxiv]{2606.15828}~[cs.SE]
\href{https://doi.org/10.48550/arXiv.2606.15828}{doi:\nolinkurl{10.48550/arXiv.2606.15828}}


\bibitem[Egyed(2011)]%
        {egyed2011inconsistencies}
\bibfield{author}{\bibinfo{person}{Alexander Egyed}.}
  \bibinfo{year}{2011}\natexlab{}.
\newblock \showarticletitle{Automatically Detecting and Tracking
  Inconsistencies in Software Design Models}.
\newblock \bibinfo{journal}{\emph{IEEE Transactions on Software Engineering}}
  \bibinfo{volume}{37}, \bibinfo{number}{2} (\bibinfo{year}{2011}),
  \bibinfo{pages}{188--204}.
\newblock
\href{https://doi.org/10.1109/TSE.2010.38}{doi:\nolinkurl{10.1109/TSE.2010.38}}


\bibitem[Galster et~al\mbox{.}(2026a)]%
        {galster2026dataset}
\bibfield{author}{\bibinfo{person}{Matthias Galster},
  \bibinfo{person}{Seyedmoein Mohsenimofidi}, \bibinfo{person}{Levi B{\"o}hme},
  \bibinfo{person}{Jai~Lal Lulla}, \bibinfo{person}{Muhammad~Auwal Abubakar},
  \bibinfo{person}{Christoph Treude}, {and} \bibinfo{person}{Sebastian
  Baltes}.} \bibinfo{year}{2026}\natexlab{a}.
\newblock \showarticletitle{A Dataset of Agentic {AI} Coding Tool
  Configurations}. In \bibinfo{booktitle}{\emph{Proceedings of the 3rd ACM
  International Conference on AI-Powered Software}}.
  \bibinfo{publisher}{Association for Computing Machinery},
  \bibinfo{address}{New York, NY, USA}, \bibinfo{pages}{314--322}.
\newblock
\shownote{Source archive: \url{https://doi.org/10.5281/zenodo.20090356}}.
\newblock
\href{https://doi.org/10.1145/3805760.3814922}{doi:\nolinkurl{10.1145/3805760.3814922}}


\bibitem[Galster et~al\mbox{.}(2026b)]%
        {galster2026configuring}
\bibfield{author}{\bibinfo{person}{Matthias Galster},
  \bibinfo{person}{Seyedmoein Mohsenimofidi}, \bibinfo{person}{Jai~Lal Lulla},
  \bibinfo{person}{Muhammad~Auwal Abubakar}, \bibinfo{person}{Christoph
  Treude}, {and} \bibinfo{person}{Sebastian Baltes}.}
  \bibinfo{year}{2026}\natexlab{b}.
\newblock \showarticletitle{Configuring Agentic {AI} Coding Tools: An
  Exploratory Study}. In \bibinfo{booktitle}{\emph{Proceedings of the 3rd ACM
  International Conference on AI-Powered Software}}.
  \bibinfo{publisher}{Association for Computing Machinery},
  \bibinfo{address}{New York, NY, USA}, \bibinfo{pages}{11--20}.
\newblock
\href{https://doi.org/10.1145/3805760.3814887}{doi:\nolinkurl{10.1145/3805760.3814887}}


\bibitem[G{\"a}rtner and G{\"o}hlich(2024)]%
        {gartner2024alice}
\bibfield{author}{\bibinfo{person}{Alexander~Elenga G{\"a}rtner} {and}
  \bibinfo{person}{Dietmar G{\"o}hlich}.} \bibinfo{year}{2024}\natexlab{}.
\newblock \showarticletitle{Automated Requirement Contradiction Detection
  through Formal Logic and {LLM}s}.
\newblock \bibinfo{journal}{\emph{Automated Software Engineering}}
  \bibinfo{volume}{31} (\bibinfo{year}{2024}), \bibinfo{pages}{49}.
\newblock
\href{https://doi.org/10.1007/s10515-024-00452-x}{doi:\nolinkurl{10.1007/s10515-024-00452-x}}


\bibitem[{GitHub}(2026)]%
        {githubCustomInstructions}
\bibfield{author}{\bibinfo{person}{{GitHub}}.} \bibinfo{year}{2026}\natexlab{}.
\newblock \bibinfo{title}{Support for different types of custom instructions}.
\newblock \bibinfo{howpublished}{GitHub Docs}.
\newblock
\urldef\tempurl%
\url{https://docs.github.com/en/copilot/reference/custom-instructions-support}
\showURL{%
Retrieved November 25, 2026 from \tempurl}


\bibitem[Gloaguen et~al\mbox{.}(2026)]%
        {gloaguen2026agents}
\bibfield{author}{\bibinfo{person}{Thibaud Gloaguen}, \bibinfo{person}{Niels
  M{\"u}ndler}, \bibinfo{person}{Mark M{\"u}ller}, \bibinfo{person}{Veselin
  Raychev}, {and} \bibinfo{person}{Martin Vechev}.}
  \bibinfo{year}{2026}\natexlab{}.
\newblock \bibinfo{title}{Evaluating {AGENTS.md}: Are Repository-Level Context
  Files Helpful for Coding Agents?}
\newblock
\showeprint[arxiv]{2602.11988}~[cs.SE]
\href{https://doi.org/10.48550/arXiv.2602.11988}{doi:\nolinkurl{10.48550/arXiv.2602.11988}}


\bibitem[He et~al\mbox{.}(2021)]%
        {he2021deberta}
\bibfield{author}{\bibinfo{person}{Pengcheng He}, \bibinfo{person}{Xiaodong
  Liu}, \bibinfo{person}{Jianfeng Gao}, {and} \bibinfo{person}{Weizhu Chen}.}
  \bibinfo{year}{2021}\natexlab{}.
\newblock \showarticletitle{{DeBERTa}: Decoding-Enhanced {BERT} with
  Disentangled Attention}. In \bibinfo{booktitle}{\emph{International
  Conference on Learning Representations}}.
\newblock
\urldef\tempurl%
\url{https://openreview.net/forum?id=XPZIaotutsD}
\showURL{%
\tempurl}


\bibitem[Khatri(2026)]%
        {khatri2026context}
\bibfield{author}{\bibinfo{person}{Prakhar Khatri}.}
  \bibinfo{year}{2026}\natexlab{}.
\newblock \bibinfo{title}{Do Context Files Help Coding Agents? A Two-Agent
  Ablation Study on Real Repositories}.
\newblock
\showeprint[arxiv]{2607.27250}~[cs.SE]
\href{https://doi.org/10.48550/arXiv.2607.27250}{doi:\nolinkurl{10.48550/arXiv.2607.27250}}


\bibitem[Lulla et~al\mbox{.}(2026)]%
        {lulla2026impact}
\bibfield{author}{\bibinfo{person}{Jai~Lal Lulla}, \bibinfo{person}{Seyedmoein
  Mohsenimofidi}, \bibinfo{person}{Matthias Galster}, \bibinfo{person}{Jie~M.
  Zhang}, \bibinfo{person}{Sebastian Baltes}, {and} \bibinfo{person}{Christoph
  Treude}.} \bibinfo{year}{2026}\natexlab{}.
\newblock \bibinfo{title}{On the Impact of {AGENTS.md} Files on the Efficiency
  of {AI} Coding Agents}.
\newblock
\showeprint[arxiv]{2601.20404}~[cs.SE]
\href{https://doi.org/10.48550/arXiv.2601.20404}{doi:\nolinkurl{10.48550/arXiv.2601.20404}}


\bibitem[Mason(2026)]%
        {mason2026arbiter}
\bibfield{author}{\bibinfo{person}{Tony Mason}.}
  \bibinfo{year}{2026}\natexlab{}.
\newblock \bibinfo{title}{Arbiter: Detecting Interference in {LLM} Agent System
  Prompts}.
\newblock
\showeprint[arxiv]{2603.08993}~[cs.SE]
\href{https://doi.org/10.48550/arXiv.2603.08993}{doi:\nolinkurl{10.48550/arXiv.2603.08993}}


\bibitem[McMillan(2026)]%
        {mcmillan2026adherence}
\bibfield{author}{\bibinfo{person}{Damon McMillan}.}
  \bibinfo{year}{2026}\natexlab{}.
\newblock \bibinfo{title}{Instruction Adherence in Coding Agent Configuration
  Files: A Factorial Study of Four File-Structure Variables}.
\newblock
\showeprint[arxiv]{2605.10039}~[cs.SE]
\href{https://doi.org/10.48550/arXiv.2605.10039}{doi:\nolinkurl{10.48550/arXiv.2605.10039}}


\bibitem[Mohsenimofidi et~al\mbox{.}(2026)]%
        {mohsenimofidi2026context}
\bibfield{author}{\bibinfo{person}{Seyedmoein Mohsenimofidi},
  \bibinfo{person}{Matthias Galster}, \bibinfo{person}{Christoph Treude}, {and}
  \bibinfo{person}{Sebastian Baltes}.} \bibinfo{year}{2026}\natexlab{}.
\newblock \showarticletitle{Context Engineering for {AI} Agents in Open-Source
  Software}. In \bibinfo{booktitle}{\emph{Proceedings of the 23rd International
  Conference on Mining Software Repositories}}. \bibinfo{publisher}{Association
  for Computing Machinery}, \bibinfo{address}{New York, NY, USA},
  \bibinfo{pages}{194--198}.
\newblock
\href{https://doi.org/10.1145/3793302.3793350}{doi:\nolinkurl{10.1145/3793302.3793350}}


\bibitem[Nuseibeh et~al\mbox{.}(2001)]%
        {nuseibeh2001inconsistency}
\bibfield{author}{\bibinfo{person}{Bashar Nuseibeh}, \bibinfo{person}{Steve~M.
  Easterbrook}, {and} \bibinfo{person}{Alessandra Russo}.}
  \bibinfo{year}{2001}\natexlab{}.
\newblock \showarticletitle{Making Inconsistency Respectable in Software
  Development}.
\newblock \bibinfo{journal}{\emph{Journal of Systems and Software}}
  \bibinfo{volume}{58}, \bibinfo{number}{2} (\bibinfo{year}{2001}),
  \bibinfo{pages}{171--180}.
\newblock
\href{https://doi.org/10.1016/S0164-1212(01)00036-X}{doi:\nolinkurl{10.1016/S0164-1212(01)00036-X}}


\bibitem[Patodiya(2026)]%
        {patodiya2026contextclashdata}
\bibfield{author}{\bibinfo{person}{Aditi Patodiya}.}
  \bibinfo{year}{2026}\natexlab{}.
\newblock \bibinfo{title}{{Context Clash}: Benchmark Data and Analysis Code for
  Cross-Tool Coding-Agent Instruction Conflicts}.
\newblock
\href{https://doi.org/10.5281/zenodo.24599998}{doi:\nolinkurl{10.5281/zenodo.24599998}}


\bibitem[Reimers(2021)]%
        {reimers2021nli}
\bibfield{author}{\bibinfo{person}{Nils Reimers}.}
  \bibinfo{year}{2021}\natexlab{}.
\newblock \bibinfo{title}{cross-encoder/nli-deberta-v3-base}.
\newblock \bibinfo{howpublished}{Hugging Face model repository}.
\newblock
\shownote{Revision dcaec5ddc7a9456405d53c33bb2d4050ca4f75cf}.
\newblock
\urldef\tempurl%
\url{https://huggingface.co/cross-encoder/nli-deberta-v3-base}
\showURL{%
\tempurl}


\bibitem[Shanto et~al\mbox{.}(2026)]%
        {shanto2026template}
\bibfield{author}{\bibinfo{person}{Mehedi~Hasan Shanto},
  \bibinfo{person}{Md.~Anaytul Islam}, \bibinfo{person}{Muhammad Asaduzzaman},
  {and} \bibinfo{person}{Alioune Ngom}.} \bibinfo{year}{2026}\natexlab{}.
\newblock \bibinfo{title}{Toward an Evidence-Based Template for Agent
  Instruction Files: An Empirical Study of Adoption, Consistency, and
  Maintenance}.
\newblock \bibinfo{howpublished}{arXiv:2611.02383}.
\newblock
\href{https://doi.org/10.48550/arXiv.2611.02383}{doi:\nolinkurl{10.48550/arXiv.2611.02383}}


\bibitem[Shepard and Albrecht(2026)]%
        {shepard2026probe}
\bibfield{author}{\bibinfo{person}{Asa Shepard} {and} \bibinfo{person}{Jeannie
  Albrecht}.} \bibinfo{year}{2026}\natexlab{}.
\newblock \bibinfo{title}{Probe-and-Refine Tuning of Repository Guidance for
  Coding Agents}.
\newblock
\showeprint[arxiv]{2606.20512}~[cs.SE]
\href{https://doi.org/10.48550/arXiv.2606.20512}{doi:\nolinkurl{10.48550/arXiv.2606.20512}}


\bibitem[Sun et~al\mbox{.}(2026)]%
        {sun2026cursorrules}
\bibfield{author}{\bibinfo{person}{Shuang Sun}, \bibinfo{person}{Jafar
  Akhoundali}, \bibinfo{person}{Arina Kudriavtseva}, \bibinfo{person}{Sengim
  Karayalcin}, {and} \bibinfo{person}{Olga Gadyatskaya}.}
  \bibinfo{year}{2026}\natexlab{}.
\newblock \bibinfo{title}{A Study of {Cursorrules} Files in {GitHub} Open
  Source Projects}.
\newblock
\shownote{Published in ICSOFT 2026; author copy}.
\newblock
\showeprint[arxiv]{2608.10622}~[cs.SE]
\href{https://doi.org/10.48550/arXiv.2608.10622}{doi:\nolinkurl{10.48550/arXiv.2608.10622}}


\bibitem[Treude and Baltes(2026)]%
        {treude2026rot}
\bibfield{author}{\bibinfo{person}{Christoph Treude} {and}
  \bibinfo{person}{Sebastian Baltes}.} \bibinfo{year}{2026}\natexlab{}.
\newblock \bibinfo{title}{Context Rot in {AI}-Assisted Software Development:
  Repurposing Documentation Consistency for {AI} Configuration Artifacts}.
\newblock
\showeprint[arxiv]{2606.09090}~[cs.SE]
\href{https://doi.org/10.48550/arXiv.2606.09090}{doi:\nolinkurl{10.48550/arXiv.2606.09090}}


\bibitem[van Lamsweerde et~al\mbox{.}(1998)]%
        {vanlamsweerde1998conflicts}
\bibfield{author}{\bibinfo{person}{Axel van Lamsweerde},
  \bibinfo{person}{Robert Darimont}, {and} \bibinfo{person}{Emmanuel Letier}.}
  \bibinfo{year}{1998}\natexlab{}.
\newblock \showarticletitle{Managing Conflicts in Goal-Driven Requirements
  Engineering}.
\newblock \bibinfo{journal}{\emph{IEEE Transactions on Software Engineering}}
  \bibinfo{volume}{24}, \bibinfo{number}{11} (\bibinfo{year}{1998}),
  \bibinfo{pages}{908--926}.
\newblock
\href{https://doi.org/10.1109/32.730542}{doi:\nolinkurl{10.1109/32.730542}}


\bibitem[Voria et~al\mbox{.}(2026)]%
        {voria2026maintain}
\bibfield{author}{\bibinfo{person}{Gianmario Voria}, \bibinfo{person}{Alfonso
  Cannavale}, \bibinfo{person}{Andrea~De Lucia}, \bibinfo{person}{Yutaro
  Kashiwa}, \bibinfo{person}{Gemma Catolino}, {and} \bibinfo{person}{Fabio
  Palomba}.} \bibinfo{year}{2026}\natexlab{}.
\newblock \bibinfo{title}{How Do Developers Maintain and Evolve Their Agents'
  Instructions? An Empirical Study}.
\newblock
\showeprint[arxiv]{2606.25257}~[cs.SE]
\href{https://doi.org/10.48550/arXiv.2606.25257}{doi:\nolinkurl{10.48550/arXiv.2606.25257}}


\bibitem[Wang et~al\mbox{.}(2026)]%
        {wang2026transfer}
\bibfield{author}{\bibinfo{person}{Yizheng Wang}, \bibinfo{person}{Tao Jiang},
  \bibinfo{person}{Jinyan Bai}, \bibinfo{person}{Zhengbin Zou},
  \bibinfo{person}{Tiancheng Xue}, \bibinfo{person}{Nan Zhang}, {and}
  \bibinfo{person}{Jie Luan}.} \bibinfo{year}{2026}\natexlab{}.
\newblock \showarticletitle{A Transfer Learning Approach for Automatic
  Conflicts Detection in Software Requirement Sentence Pairs Based on Dual
  Encoders}.
\newblock \bibinfo{journal}{\emph{PLOS ONE}} \bibinfo{volume}{21},
  \bibinfo{number}{3} (\bibinfo{year}{2026}), \bibinfo{pages}{e0344174}.
\newblock
\href{https://doi.org/10.1371/journal.pone.0344174}{doi:\nolinkurl{10.1371/journal.pone.0344174}}


\bibitem[Yan(2026)]%
        {yan2026deny}
\bibfield{author}{\bibinfo{person}{Ting Yan}.} \bibinfo{year}{2026}\natexlab{}.
\newblock \bibinfo{title}{When ``Do Not'' Is Not Deny: Security Rules in
  {CLAUDE.md} vs Built-In Controls}.
\newblock
\showeprint[arxiv]{2608.23550}~[cs.HC]
\href{https://doi.org/10.48550/arXiv.2608.23550}{doi:\nolinkurl{10.48550/arXiv.2608.23550}}


\bibitem[Zhang et~al\mbox{.}(2026)]%
        {zhang2026guardrails}
\bibfield{author}{\bibinfo{person}{Xing Zhang}, \bibinfo{person}{Guanghui
  Wang}, \bibinfo{person}{Yanwei Cui}, \bibinfo{person}{Wei Qiu},
  \bibinfo{person}{Ziyuan Li}, \bibinfo{person}{Bing Zhu}, {and}
  \bibinfo{person}{Peiyang He}.} \bibinfo{year}{2026}\natexlab{}.
\newblock \bibinfo{title}{Guardrails Beat Guidance: A Large-Scale Study of
  Rules, Skills, and Persistent Configuration for Coding Agents}.
\newblock
\shownote{Version 2, May 2026}.
\newblock
\showeprint[arxiv]{2604.11088}~[cs.AI]
\href{https://doi.org/10.48550/arXiv.2604.11088}{doi:\nolinkurl{10.48550/arXiv.2604.11088}}


\end{thebibliography}

\end{document}